\documentclass[12pt]{article}
\usepackage{amssymb}
\usepackage{amsmath}
\usepackage{booktabs}
\usepackage{contour}
\contourlength{0.3pt}
\contournumber{32}

\newcommand{\hollow}[1]{%
	\text{\textcolor{white}{\contour{black}{#1}}}}

\renewcommand{\theequation}{\arabic{section}.\arabic{equation}}

\begin{document}



\def\a{\alpha}
\def\b{\beta}
\def\d{\delta}
\def\e{\epsilon}
\def\g{\gamma}
\def\h{\mathfrak{h}}
\def\k{\kappa}
\def\l{\lambda}
\def\o{\omega}
\def\p{\wp}
\def\r{\rho}
\def\t{\tau}
\def\s{\sigma}
\def\z{\zeta}
\def\x{\xi}
\def\V={{{\bf\rm{V}}}}
 \def\A{{\cal{A}}}
 \def\B{{\cal{B}}}
 \def\C{{\cal{C}}}
 \def\D{{\cal{D}}}
\def\G{\Gamma}
\def\K{{\cal{K}}}
\def\O{\Omega}
\def\R{\bar{R}}
\def\T{{\cal{T}}}
\def\L{\Lambda}
\def\f{E_{\tau,\eta}(sl_2)}
\def\E{E_{\tau,\eta}(sl_n)}
\def\Zb{\mathbb{Z}}
\def\Cb{\mathbb{C}}

\def\R{\overline{R}}

\def\beq{\begin{equation}}
\def\eeq{\end{equation}}
\def\bea{\begin{eqnarray}}
\def\eea{\end{eqnarray}}
\def\ba{\begin{array}}
\def\ea{\end{array}}
\def\no{\nonumber}
\def\le{\langle}
\def\re{\rangle}
\def\lt{\left}
\def\rt{\right}

\newtheorem{Theorem}{Theorem}
\newtheorem{Definition}{Definition}
\newtheorem{Proposition}{Proposition}
\newtheorem{Lemma}{Lemma}
\newtheorem{Corollary}{Corollary}
\newcommand{\proof}[1]{{\bf Proof. }
        #1\begin{flushright}$\Box$\end{flushright}}

\baselineskip=20pt

\newfont{\elevenmib}{cmmib10 scaled\magstep1}
\newcommand{\preprint}{
   \begin{flushleft}
   \end{flushleft}\vspace{-1.3cm}
   \begin{flushright}\normalsize
   \end{flushright}}
\newcommand{\Title}[1]{{\baselineskip=26pt
   \begin{center} \Large \bf #1 \\ \ \\ \end{center}}}
\newcommand{\Author}
{\begin{center}
   \large \bf
Yi Qiao${}^{a,b,c,d}$,~Pei Sun${}^{b,c,d,e}$,~Xiaotian Xu${}^{a,b,c,d,\,1}$, ~Junpeng Cao${}^{f,g,\,1}$,~Guang-Liang Li${}^{h,\,1}$,~Wen-Li Yang${}^{a,b,c,d,\,1}$,
 ~Kangjie Shi${}^a$, and~Yupeng Wang${}^{f,\,}\footnote{Corresponding authors}$

 \end{center}}

\newcommand{\Address}{\begin{center}

     ${}^a$ Institute of Modern Physics, Northwest University,
     Xian 710127, China\\
     ${}^b$ Shaanxi Key Laboratory for Theoretical Physics Frontiers,  Xian 710127, China\\
     ${}^c$ Peng Huanwu Center for Fundamental Theory, Xian 710127, China\\
     ${}^d$ Fundamental Discipline Research Center for Quantum Science and Technology of Shaanxi Province, Xian 710127, China\\
     ${}^e$ School of Physics, Northwest University,  Xian 710127, China\\
     ${}^f$ Beijing National Laboratory for Condensed Matter
           Physics, Institute of Physics, Chinese Academy of Sciences, Beijing
           100190, China\\
    ${}^g$School of Physical Sciences, University of Chinese Academy of Sciences, Beijing 100049, China\\
     ${}^h$ Department of Applied Physics, Xian Jiaotong University, Xian 710049, China\\
     E-mails: qiaoyi\_joy@foxmail.com,\, sunpei@nwu.edu.cn,\, xtxu@nwu.edu.cn,\, junpengcao@iphy.ac.cn,\, leegl@mail.xjtu.edu.cn,\, wlyang@nwu.edu.cn,\, kjshi@nwu.edu.cn,\, yupeng@iphy.ac.cn

   \end{center}}
\newcommand{\Accepted}[1]{\begin{center}
   {\large \sf #1}\\ \vspace{1mm}{\small \sf Accepted for Publication}
   \end{center}}
\preprint
\thispagestyle{empty}

\Title{Exact solution of the elliptic  $D^{(2)}_{2}$ Spin chain with the off-diagonal boundary terms } \Author

\Address
\vspace{0.18cm}

\begin{abstract}
The  elliptic  $D^{(2)}_2$ quantum spin chain with the integrable off-diagonal boundary terms has been studied in the framework of the off-diagonal Bethe ansatz method.
Basing on the very fact of the factorization for the R-matrix and the corresponding K-matrices, we give the exact solution of the model which can be expressed in terms of
an  inhomogeneous T-Q relation.

\vspace{0.18truecm}
\noindent {\it PACS:} 75.10.Pq, 03.65.Vf, 71.10.Pm

\noindent {\it Keywords}: Spin chain; Yang-Baxter equation; Bethe
Ansatz; $T-Q$ relation
\end{abstract}
\newpage

\section{Introduction}
\label{intro} \setcounter{equation}{0}

The studies of the antiferromagnetic (AF) Potts models \cite{Pot52, Bax82, bax2, Sal91, Jac06} and the staggered trigonometric six-vertex model (or the XXZ spin-$\frac{1}{2}$ chain) \cite{Tem71, Bax76, IKh08, Can13, Fra14, Baz19} have been shown \cite{Rob20, Rob21} to be related to the $D^{(2)}_2$ model whose R-matrix is associated with the twisted affine algebra $D^{(2)}_2$ \cite{Baz85, Jim86, Baz87}. Moreover, an open $D^{(2)}_2$ spin chain with some integrable boundary condition possesses the lattice regularization of a non-compact boundary conformal field theory (CFT) and is closely related to the $SL(2, \mathbb{R})/U(1)$ Euclidean black hole and the string theory \textcolor{black}{\cite{Baz19, Wit91, Dij92, Mal01, Mal01-1, Han02, Baz20}}. These significant findings of the correspondence  have paved the way to studying the associated problems by the Bethe ansatz method. Therefore, the $D^{(2)}_2$ spin chain with some integrable boundary conditions \textcolor{black}{has been intensively investigated} \cite{Mar99, Mar00, Mal06, Nep17, Nep18, Nep19, Baz21, Baz21-1, Nep21, Li22}.

It is \textcolor{black}{well-known} that the eight-vertex model (or the XYZ spin-$\frac 12$ chain) is an integrable elliptic (anisotropic) generalization of the trigonometric six-vertex model and itself is an important \textcolor{black}{and} typical model in statistical
physics, one-dimensional magnetism \cite{bax2, 2-baxter1, 2-baxter1-1, xyz2, yb, takahashi, Wan15}. The exact solution has been intensively studied \cite{xyz2, yb, takahashi, Wan15, Hou93, Veg94, Ina94, Hou95, Fan96, Yan06, Cao13,  Cao14}. Very recently, an integrable elliptic generalization of the $D^{(2)}_2$ model has been proposed \cite{Qia26}, whose R-matrix is equivalent to the original $D^{(2)}_2$ one under the trigonometric limit.  Following the method proposed in \textcolor{black}{\cite{Wan15, Cao1}},  the exact solution of the closed elliptic $D^{(2)}_2$ spin chain (or with the periodic condition) was obtained.

In this paper, we further investigate the exact solution of the open elliptic  $D^{(2)}_2$ quantum spin chain with integrable off-diagonal boundary terms.
The structure of the paper is organized as follows.  Section 2 serves as an introduction of our notations and some basic ingredients.
After briefly reviewing the integrable elliptic generalization of the $D^{(2)}_2$ model by giving the associated R-matrix $\mathbb{R}(u)$, we construct a class
of the K-matrices which are the solutions of the reflection equation (RE) and its dual with 6 free boundary parameters. In general, the K-matrices cannot be diagonalized simultaneously. In
Section 3, the factorization of the R-matrix $\mathbb{R}(u)$ and the associated K-matrices are presented, which plays an important role to derive the product form of \textcolor{black}{the associated transfer matrices}.
\textcolor{black}{In} Section 4, we give the exact solution of the model which can be expressed in terms of
an inhomogeneous T-Q relation. Some detailed \textcolor{black}{technical} derivations are presented in the Appendices A $\&$ B.


\section{ Transfer matrix}
\label{XYZ} \setcounter{equation}{0}

Let us fix $\tau$ such that ${\rm Im}(\tau)>0$ and a generic
complex number $\eta$. Introduce the elliptic functions
\begin{eqnarray} &&\theta\left[
\begin{array}{c}
a\\b
\end{array}\right](u,\tau)=\sum_{m=-\infty}^{\infty}
\exp\left\{i\pi\left[(m+a)^2\tau+2(m+a)(u+b)\right]\right\},\label{Function-a-b}\\
&&\s(u)=\theta\left[\begin{array}{c}\frac{1}{2}\\[6pt]\frac{1}{2}
\end{array}\right](u,\tau),\quad \zeta(u)=\frac{\partial}{\partial u}
\left\{\ln\s(u)\right\}.\label{Function}
\end{eqnarray}

Let $\mathbb{V}$ be a $4$-dimensional vector space. We introduce \textcolor{black}{an} R-matrix $\mathbb{R}(u)\in {\rm
End}(\mathbb{V}\otimes \mathbb{V})$ associated the elliptic $D^{(2)}_2$ model which was proposed in \cite{Qia26} given by  \begingroup\footnotesize\setlength{\arraycolsep}{2.5pt}\renewcommand{\arraystretch}{1.03}\bea
\hspace{-0.16truecm}\mathbb{R}(u)\hspace{-0.12truecm}=\hspace{-0.12truecm}\Omega(u)\hspace{-0.16truecm}\left(\begin{array}{cccc|cccc|cccc|cccc}
r_{1} & 0 & 0 & r_{2} & 0 & r_{3} & r_{4} & 0 & 0 & r_{5} & r_{3} & 0 & r_{2} & 0 & 0 & r_{6}\\
0 & r_{7} & 0 & 0 & r_{8} & 0 & 0 & r_{9} & -r_{10} & 0 & 0 & r_{11} & 0 & 0 & 0 & 0\\
0 & 0 & r_{7} & 0 & r_{10} & 0 & 0 & r_{12} & r_{13} & 0 & 0 & -r_{9} & 0 & 0 & 0 & 0\\
-r_{2} & 0 & 0 & r_{14} & 0 & r_{15} & r_{16} & 0 & 0 & r_{16} & r_{17} & 0 & r_{18} & 0 & 0 & -r_{2}\\
\hline
0 & r_{13} & r_{10} & 0 & r_{7} & 0 & 0 & 0 & 0 & 0 & 0 & 0 & 0 & -r_{9} & r_{12} & 0\\
r_{3} & 0 & 0 & -r_{17} & 0 & r_{19} & r_{20} & 0 & 0 & r_{20} & r_{21} & 0 & -r_{15} & 0 & 0 & r_{3}\\
-r_{5} & 0 & 0 & r_{16} & 0 & -r_{20} & r_{22} & 0 & 0 & r_{23} & -r_{20} & 0 & r_{16} & 0 & 0 & -r_{4}\\
0 & r_{9} & r_{11} & 0 & 0 & 0 & 0 & r_{7} & 0 & 0 & 0 & 0 & 0 & r_{8} & -r_{10} & 0\\
\hline
0 & -r_{10} & r_{8} & 0 & 0 & 0 & 0 & 0 & r_{7} & 0 & 0 & 0 & 0 & r_{11} & r_{9} & 0\\
-r_{4} & 0 & 0 & r_{16} & 0 & -r_{20} & r_{23} & 0 & 0 & r_{22} & -r_{20} & 0 & r_{16} & 0 & 0 & -r_{5}\\
r_{3} & 0 & 0 & -r_{15} & 0 & r_{21} & r_{20} & 0 & 0 & r_{20} & r_{19} & 0 & -r_{17} & 0 & 0 & r_{3}\\
0 & r_{12} & -r_{9} & 0 & 0 & 0 & 0 & 0 & 0 & 0 & 0 & r_{7} & 0 & r_{10} & r_{13} & 0\\
\hline
-r_{2} & 0 & 0 & r_{18} & 0 & r_{17} & r_{16} & 0 & 0 & r_{16} & r_{15} & 0 & r_{14} & 0 & 0 & -r_{2}\\
0 & 0 & 0 & 0 & -r_{9} & 0 & 0 & r_{13} & r_{12} & 0 & 0 & r_{10} & 0 & r_{7} & 0 & 0\\
0 & 0 & 0 & 0 & r_{11} & 0 & 0 & -r_{10} & r_{9} & 0 & 0 & r_{8} & 0 & 0 & r_{7} & 0\\
r_{6} & 0 & 0 & r_{2} & 0 & r_{3} & r_{5} & 0 & 0 & r_{4} & r_{3} & 0 & r_{2} & 0 & 0 & r_{1}\\
\end{array}\right)\hspace{-0.12truecm}.\label{r-matrix}\eea
\endgroup
The non-vanishing matrix elements are given by
\begingroup\fontsize{9}{11}\selectfont\allowdisplaybreaks[4]
\begin{alignat}{2}
r_{1}(u)&=-\beta(z)^2[\beta(y)-\beta(\eta)^2\beta(x)][\beta(y)+\beta(\eta)^2\beta(x)],\quad &r_{2}(u)&=\beta(\eta)^2\beta(u)\beta(z)\beta_1(y,x),\notag\\[3pt]
r_{3}(u)&=\beta(\eta)\beta(u)\beta(x)\beta(z)\beta_1(\eta,y),\quad &r_{4}(u)&=-\beta(\eta)\beta(x)\beta(z)^2\beta_1(\eta,y),\notag\\[3pt]
r_{5}(u)&=-\beta(\eta)\beta(u)^2\beta(x)\beta(z)^2\beta_2(\eta,y),\quad &r_{6}(u)&=-\beta(\eta)^2\beta(u)^2\beta(z)^2\beta_1(y,x),\notag\\[3pt]
r_{7}(u)&=-\beta(u)\beta(y)\beta(x)\beta(z)\beta_2(\eta,\eta),\quad &r_{8}(u)&=\beta(\eta)\beta(y)\beta_1(\eta,x),\notag\\[3pt]
r_{9}(u)&=-\beta(\eta)\beta(u)\beta(y)\beta(z)\beta_1(\eta,x),\quad &r_{10}(u)&=\beta(\eta)\beta(u)\beta(y)\beta(z)\beta_2(\eta,x),\notag\\[3pt]
r_{11}(u)&=\beta(\eta)\beta(u)^2\beta(y)\beta_1(\eta,x),\quad &r_{12}(u)&=-\beta(\eta)\beta(u)^2\beta(y)\beta(z)^2\beta_2(\eta,x),\notag\\[3pt]
r_{13}(u)&=-\beta(\eta)\beta(y)\beta(z)^2\beta_2(\eta,x),\quad &r_{14}(u)&=\beta(u)^2[\beta(\eta)^2\beta(y)-\beta(x)][\beta(\eta)^2\beta(y)+\beta(x)],\notag\\[3pt]
r_{15}(u)&=\beta(\eta)\beta(u)^2\beta(x)\beta_2(\eta,y),\quad &r_{16}(u)&=-\beta(\eta)\beta(u)\beta(x)\beta(z)\beta_2(\eta,y),\notag\\[3pt]
r_{17}(u)&=\beta(\eta)\beta(x)\beta_1(\eta,y),\quad &r_{18}(u)&=\beta(\eta)^2\beta_1(y,x),\notag\\[3pt]
r_{19}(u)&=[\beta(\eta)^2-\beta(y)\beta(x)][\beta(\eta)^2+\beta(y)\beta(x)],\quad &r_{20}(u)&=-\beta(\eta)^2\beta(u)\beta(z)\beta_2(y,x),\notag\\[3pt]
r_{21}(u)&=\beta(\eta)^2\beta(u)^2\beta_2(y,x),\quad &r_{22}(u)&=\beta(u)^2\beta(z)^2[\beta(\eta)^2\beta(y)\beta(x)-1][\beta(\eta)^2\beta(y)\beta(x)+1],\notag\\[3pt]
r_{23}(u)&=-\beta(\eta)^2\beta(z)^2\beta_2(y,x).
\label{r-func}\end{alignat}
\endgroup
where the normalization factor $\Omega(u)$ is given by
\bea
\Omega(u)=\frac{[\theta_0(u)\theta_0(y)\theta_0(x)\theta_0(z)]^2}
{\theta_0(0)^4\theta_1(\eta)^4}.
\eea
For compactness, we have introduced $x=u+\frac12$, $y=u+\eta$, $z=u+\eta+\frac12$, and $\beta(u)$, $\beta_i(v,w)$ given by
\bea
\beta_1(v,w)&=\frac{\theta_0(0)^2\theta_1(v+w)\theta_1(v-w)}
{\theta_0(v)^2\theta_0(w)^2}=\beta(v)^2-\beta(w)^2,\\[4pt]
\beta_2(v,w)&=\frac{\theta_0(0)^2\theta_0(v+w)\theta_0(v-w)}
{\theta_0(v)^2\theta_0(w)^2}=1-\beta(v)^2\beta(w)^2,
\eea
with
\bea
\theta_0(v)=\theta\!\begin{bmatrix}0\\\frac12\end{bmatrix}(v,2\tau),\quad \theta_1(v)=\theta\!\begin{bmatrix}\textcolor{black}{\frac12}\\[2pt]\textcolor{black}{\frac12}\end{bmatrix}(v,2\tau),\quad \beta(v)=\frac{\theta_1(v)}{\theta_0(v)}.
\eea
Here $u$ is the spectral parameter and $\eta$ is the so-called
crossing parameter. The R-matrix given by (\ref{r-matrix})-(\ref{r-func}) satisfies the quantum Yang-Baxter equation (QYBE) \textcolor{black}{\cite{bax2, yb, yang1, yang2}}
\begin{eqnarray}
\mathbb{R}_{\hollow{1}\, \hollow{2}}(u_1-u_2)\,\mathbb{R}_{\hollow{1}\,\hollow{3}}(u_1-u_3)\,\mathbb{R}_{\hollow{2}\,\hollow{3}}(u_2-u_3)=
\mathbb{R}_{\hollow{2}\,\hollow{3}}(u_2-u_3)\,\mathbb{R}_{\hollow{1}\,\hollow{3}}(u_1-u_3)\,\mathbb{R}_{\hollow{1}\,\hollow{2}}(u_1-u_2).\label{QYB}
\end{eqnarray}
In addition to the QYBE, the R-matrix also satisfies the properties:
\bea
&&\hspace{-1.5cm}\mbox{ Initial
condition}:\,\mathbb{R}_{\hollow{1}\,\hollow{2}}(0)=\Theta_0\, \mathbb{P}_{\hollow{1}\,\hollow{2}},\quad \Theta_0=\rho_1(\frac{1}{2}),\label{Int-R}\\
&&\hspace{-1.5cm}\mbox{ Unitarity
relation}:\,\mathbb{R}_{\hollow{1}\,\hollow{2}}(u)\mathbb{R}_{\hollow{2}\,\hollow{1}}(-u)= \Theta_1(u)\times\,{\rm id},
\quad \Theta_1(u)=\rho_1^2(u-\frac{1}{2})\,\rho^2_1(u),\label{Unitarity}\\
&&\hspace{-1.5cm}\mbox{ Crossing-
Unitarity}:\,\mathbb{R}^{t_{\hollow{2}}}_{\hollow{1}\,\hollow{2}}(u)\,\mathbb{R}^{t_{\hollow{2}}}_{\hollow{2}\,\hollow{1}}(-u-2\eta)=\Theta_2(u)\times\,{\rm id},\,\Theta_2(u)=\rho_2^2(u-\frac{1}{2})\,\rho^2_2(u),
\label{crosing-unitarity}
\eea
where the functions $\rho_1(u)$ and $\rho_2(u)$ will be  respectively given later (see (\ref{Unitarity-B}) and (\ref{crosing-unitarity-B}) in the next section),
and $\mathbb{R}_{\hollow{2}\,\hollow{1}}(u)=\mathbb{P}_{\hollow{1}\,\hollow{2}}\mathbb{R}_{\hollow{1}\,\hollow{2}}(u)\mathbb{P}_{\hollow{1}\,\hollow{2}}$ with $\mathbb{P}_{\hollow{1}\,\hollow{2}}$ being
the usual permutation operator and $t_{\hollow{i}}$ denotes transposition in
the $\hollow{i}$-th space. Throughout this paper we adopt the standard notations: for
any matrix $\mathbb{A}\in {\rm End}(\mathbb{V})$, $\mathbb{A}_{\hollow{j}}$ is an embedding operator
in the tensor space $\mathbb{V}\otimes \mathbb{V}\otimes\cdots\otimes\mathbb{V}$, which acts
as $\mathbb{A}$ on the $\hollow{j}$-th space and as identity on the other factor
spaces; $\mathbb{R}_{\hollow{i}\,\hollow{j}}(u)$ is an embedding operator of R-matrix in the
tensor space, which acts as identity on the factor spaces except
for the $\hollow{i}$-th and $\hollow{j}$-th ones.

Let us introduce the monodromy matrices $\mathbb{T}_{\hollow{0}}(u)$ and $\hat{\mathbb{T}}_{\hollow{0}}(u)$ associated with the elliptic
$D^{(2)}_2$ R-matrix $\mathbb{R}(u)$ given by (\ref{r-matrix})-(\ref{r-func}) as follows \textcolor{black}{\cite{yb, Sky88}}
\begin{eqnarray}
&&\mathbb{T}_{\hollow{0}}(u)=\mathbb{R}_{\hollow{0}\,\hollow{N}}(u)\cdots\mathbb{R}_{\hollow{0}\,\hollow{1}}(u),\label{Mon-1}\\[6pt]
&&\hat{\mathbb{T}}_{\hollow{0}}(u)=\mathbb{R}_{\hollow{1}\,\hollow{0}}(u)\cdots\mathbb{R}_{\hollow{N}\,\hollow{0}}(u).\label{Mon-2}
\end{eqnarray}
In order to impose some integrable boundary interaction terms, besides the R-matrix one also needs to introduce the reflection matrices (i.e. K-matrices): $\mathbb{K}^{\pm}_{\hollow{0}}(u)$. Associated with
the elliptic $D^{(2)}_2$ R-matrix $\mathbb{R}(u)$ the K-matrix:  $\mathbb{K}^{-}_{\hollow{0}}(u)$  should satisfy the RE \cite{Che84}
\bea
\mathbb{R}_{\hollow{1}\,\hollow{2}}(u-v)\,\mathbb{K}^{-}_{\hollow{1}}(u)\,\mathbb{R}_{\hollow{2}\,\hollow{1}}(u+v)\,\mathbb{K}^{-}_{\hollow{2}}(v)=
\mathbb{K}^{-}_{\hollow{2}}(v)\,\mathbb{R}_{\hollow{1}\,\hollow{2}}(u+v)\,\mathbb{K}^{-}_{\hollow{1}}(u)\,\mathbb{R}_{\hollow{2}\,\hollow{1}}(u-v),\label{RE-1}
\eea
while the corresponding K-matrix: $\mathbb{K}^{+}_{\hollow{0}}(u)$ has to satisfy the associated dual RE due to the relation (\ref{crosing-unitarity})
\bea
\mathbb{R}_{\hollow{1}\,\hollow{2}}(v\hspace{-0.08truecm}-\hspace{-0.08truecm}u)\,\mathbb{K}^{+}_{\hollow{1}}(u)\, \mathbb{R}_{\hollow{2}\,\hollow{1}}(\hspace{-0.08truecm}-\hspace{-0.08truecm}u-\hspace{-0.08truecm}v\hspace{-0.08truecm}-\hspace{-0.08truecm}2\eta)\,\mathbb{K}^{+}_{\hollow{2}}(v)=
\mathbb{K}^{+}_{\hollow{2}}(v)\,\mathbb{R}_{\hollow{1}\,\hollow{2}}(\hspace{-0.08truecm}-\hspace{-0.08truecm}u\hspace{-0.08truecm}-\hspace{-0.08truecm}v\hspace{-0.08truecm}-\hspace{-0.08truecm}2\eta)\,
\mathbb{K}^{+}_{\hollow{1}}(u)\,\mathbb{R}_{\hollow{2}\,\hollow{1}}(v\hspace{-0.08truecm}-\hspace{-0.08truecm}u).\label{DRE-1}
\eea
Here we give some K-matrix $\mathbb{K}^{-}(u)$ which generally has the non-vanishing off-diagonal matrix elements and  $3$ free boundary parameters: $\{c^{(-)}_l,\,l=x,y,z\}$, which satisfies the RE (\ref{RE-1}) corresponding \textcolor{black}{to} the R-matrix $\mathbb{R}(u)$ given by (\ref{r-matrix}):
\bea
\mathbb{K}^{-}(u)=\textcolor{black}{\frac{\sigma(\eta)\sigma^2(2u-\frac12)}{4\sigma(2u+2\eta)}}\,\lt(\begin{array}{llll}k_{11}(u)&k_{12}(u)&k_{13}(u)&k_{14}(u)\\
k_{21}(u)&k_{22}(u)&k_{23}(u)&k_{24}(u)\\
k_{31}(u)&k_{32}(u)&k_{33}(u)&k_{34}(u)\\
k_{41}(u)&k_{42}(u)&k_{43}(u)&k_{44}(u)
\end{array}\rt), \label{K-matrix-1}
\eea
where the four representative matrix elements are given by
\begingroup\footnotesize
\begin{subequations}\label{K-matrix-elements-1}
\begin{flalign}
&\makebox[0.88\linewidth][l]{$\displaystyle\begin{aligned}[c]
k_{11}(u)&=
\bar a(2u)\,
\frac{\bigl[c_z^{(-)}\sigma(u+\frac14)-\sigma(u-\frac14)\bigr]
      \bigl[c_z^{(-)}\sigma(u-\frac14)+\sigma(u+\frac14)\bigr]}
     {\sigma^2(u-\frac14)\sigma^2(u+\frac14)} -\bar c(2u)e^{-2i\pi u}\\[7pt]
&\qquad\qquad\times
\frac{\bigl[c_x^{(-)}\sigma(u-\frac14+\frac\tau2)+i c_y^{(-)}\sigma(u+\frac14+\frac\tau2)\bigr]
\bigl[c_x^{(-)}\sigma(u+\frac14+\frac\tau2)+i c_y^{(-)}\sigma(u-\frac14+\frac\tau2)\bigr]}
{\sigma^2(u-\frac14+\frac\tau2)\sigma^2(u+\frac14+\frac\tau2)}
,
\end{aligned}$} &&\\[8pt]
&\makebox[0.88\linewidth][l]{$\displaystyle\begin{aligned}[c]
k_{12}(u)&= e^{i\pi(\frac14-u)}\Bigg\{\bar b(2u)\,\frac{\bigl[\sigma(u+\frac14)+c_z^{(-)}\sigma(u-\frac14)\bigr]\bigl[i c_x^{(-)}\sigma(u-\frac14+\frac\tau2)-c_y^{(-)}\sigma(u+\frac14+\frac\tau2)\bigr]}{\sigma(u-\frac14)\sigma(u+\frac14)\sigma(u-\frac14+\frac\tau2)\sigma(u+\frac14+\frac\tau2)}\\[7pt]
&\quad\quad +\bar d(2u)\,\frac{\bigl[c_z^{(-)}\sigma(u+\frac14)-\sigma(u-\frac14)\bigr]\bigl[c_x^{(-)}\sigma(u+\frac14+\frac\tau2)+i c_y^{(-)}\sigma(u-\frac14+\frac\tau2)\bigr]}{\sigma(u-\frac14)\sigma(u+\frac14)\sigma(u-\frac14+\frac\tau2)\sigma(u+\frac14+\frac\tau2)}
\Bigg\},
\end{aligned}$} &&\\[8pt]
&\makebox[0.88\linewidth][l]{$\displaystyle\begin{aligned}[c]
k_{13}(u)&= e^{i\pi(\frac14-u)}\Bigg\{\bar a(2u)\,\frac{\bigl[c_z^{(-)}\sigma(u+\frac14)-\sigma(u-\frac14)\bigr]\bigl[c_x^{(-)}\sigma(u+\frac14+\frac\tau2)-i c_y^{(-)}\sigma(u-\frac14+\frac\tau2)\bigr]}{\sigma(u-\frac14)\sigma(u+\frac14)\sigma(u-\frac14+\frac\tau2)\sigma(u+\frac14+\frac\tau2)}\\[7pt]
&\quad\quad +\bar c(2u)\,\frac{\bigl[\sigma(u+\frac14)-c_z^{(-)}\sigma(u-\frac14)\bigr]\bigl[i c_x^{(-)}\sigma(u-\frac14+\frac\tau2)-c_y^{(-)}\sigma(u+\frac14+\frac\tau2)\bigr]}{\sigma(u-\frac14)\sigma(u+\frac14)\sigma(u-\frac14+\frac\tau2)\sigma(u+\frac14+\frac\tau2)}
\Bigg\},
\end{aligned}$} &&\\[8pt]
&\makebox[0.88\linewidth][l]{$\displaystyle\begin{aligned}[c]
k_{14}(u)&= \bar d(2u)\,\frac{\bigl[c_z^{(-)}\sigma(u+\frac14)-\sigma(u-\frac14)\bigr]\bigl[\sigma(u+\frac14)-c_z^{(-)}\sigma(u-\frac14)\bigr]}{\sigma^2(u-\frac14)\sigma^2(u+\frac14)} -\bar b(2u)e^{-2i\pi u}\\[7pt]
&\qquad\qquad \times \frac{\bigl[c_x^{(-)}\sigma(u+\frac14+\frac\tau2)-i c_y^{(-)}\sigma(u-\frac14+\frac\tau2)\bigr]\bigl[c_x^{(-)}\sigma(u-\frac14+\frac\tau2)+i c_y^{(-)}\sigma(u+\frac14+\frac\tau2)\bigr]}{\sigma^2(u-\frac14+\frac\tau2)\sigma^2(u+\frac14+\frac\tau2)}
.
\end{aligned}$} &&
\end{flalign}
\end{subequations}
\endgroup
\textcolor{black}{Here four elliptical functions $\bar a(u)$, $\bar b(u)$, $\bar c(u)$ and $\bar d(u)$ in (\ref{K-matrix-elements-1}) are given by} \cite{bax2}
\begin{equation}\label{K-matrix-weight-functions}\begin{aligned}
\bar{a}(u)\hspace{-0.1truecm}=
\hspace{-0.1truecm}\frac{\theta\lt[\begin{array}{c} 0\\\frac{1}{2}
\end{array}\rt]\hspace{-0.16truecm}(u,2\tau)\hspace{0.12truecm}
\theta\lt[\begin{array}{c} \frac{1}{2}\\[2pt]\frac{1}{2}
\end{array}\rt]\hspace{-0.16truecm}(u+\eta,2\tau)}{\theta\lt[\begin{array}{c} 0\\\frac{1}{2}
\end{array}\rt]\hspace{-0.16truecm}(0,2\tau)\hspace{0.12truecm}
\theta\lt[\begin{array}{c} \frac{1}{2}\\[2pt]\frac{1}{2}
\end{array}\rt]\hspace{-0.16truecm}(\eta,2\tau)},\quad
\bar{b}(u)\hspace{-0.1truecm}=\hspace{-0.1truecm}\frac{\theta\lt[\begin{array}{c}
\frac{1}{2}\\[2pt]\frac{1}{2}
\end{array}\rt]\hspace{-0.16truecm}(u,2\tau)\hspace{0.12truecm}
 \theta\lt[\begin{array}{c} 0\\\frac{1}{2}
\end{array}\rt]\hspace{-0.16truecm}(u+\eta,2\tau)}
{\theta\lt[\begin{array}{c} 0\\\frac{1}{2}
\end{array}\rt]\hspace{-0.16truecm}(0,2\tau)\hspace{0.12truecm}
\theta\lt[\begin{array}{c} \frac{1}{2}\\[2pt]\frac{1}{2}
\end{array}\rt]\hspace{-0.16truecm}(\eta,2\tau)},\\
\bar{c}(u)\hspace{-0.1truecm}=
\hspace{-0.1truecm}\frac{\theta\lt[\begin{array}{c} 0\\\frac{1}{2}
\end{array}\rt]\hspace{-0.16truecm}(u,2\tau)\hspace{0.12truecm}
 \theta\lt[\begin{array}{c} 0\\\frac{1}{2}
\end{array}\rt]\hspace{-0.16truecm}(u+\eta,2\tau)}
{\theta\lt[\begin{array}{c} 0\\\frac{1}{2}
\end{array}\rt]\hspace{-0.16truecm}(0,2\tau)\hspace{0.12truecm}
\theta\lt[\begin{array}{c} 0\\\frac{1}{2}
\end{array}\rt]\hspace{-0.16truecm}(\eta,2\tau)},\quad
\bar{d}(u)\hspace{-0.1truecm}=\hspace{-0.1truecm}\frac{\theta\lt[\begin{array}{c}
\frac{1}{2}\\[2pt]\frac{1}{2}
\end{array}\rt]\hspace{-0.16truecm}(u,2\tau)\hspace{0.12truecm}
 \theta\lt[\begin{array}{c} \frac{1}{2}\\[2pt]\frac{1}{2}
\end{array}\rt]\hspace{-0.16truecm}(u+\eta,2\tau)}
{\theta\lt[\begin{array}{c} 0\\\frac{1}{2}
\end{array}\rt]\hspace{-0.16truecm}(0,2\tau)\hspace{0.12truecm}
\theta\lt[\begin{array}{c} 0\\\frac{1}{2}
\end{array}\rt]\hspace{-0.16truecm}(\eta,2\tau)}.
\end{aligned}\end{equation}
The remaining matrix elements are given by
\begingroup\footnotesize
\begin{equation}
\label{K-matrix-elements-remaining}
\begin{alignedat}{2}
k_{22}(u)&=e^{2i\pi u}k_{11}(u;\eta+\tau,c_x^{(-)},c_y^{(-)},c_z^{(-)}), &\quad k_{44}(u)&=k_{11}(u;\eta,c_x^{(-)},-c_y^{(-)},-c_z^{(-)}),\\[4pt]
k_{33}(u)&=e^{2i\pi u}k_{11}(u;\eta+\tau,c_x^{(-)},-c_y^{(-)},-c_z^{(-)}), &\quad k_{23}(u)&=e^{2i\pi u}k_{14}(u;\eta+\tau,c_x^{(-)},c_y^{(-)},c_z^{(-)}),\\[4pt]
k_{41}(u)&=k_{14}(u;\eta,c_x^{(-)},-c_y^{(-)},-c_z^{(-)}), &\quad k_{32}(u)&=e^{2i\pi u}k_{14}(u;\eta+\tau,c_x^{(-)},-c_y^{(-)},-c_z^{(-)}),\\[4pt]
k_{21}(u)&=k_{12}(-u;-\eta,-c_x^{(-)},c_y^{(-)},-c_z^{(-)}), &\quad k_{43}(u)&=k_{12}(u;\eta,c_x^{(-)},-c_y^{(-)},-c_z^{(-)}),\\[4pt]
k_{34}(u)&=k_{12}(-u;-\eta,-c_x^{(-)},-c_y^{(-)},c_z^{(-)}), &\quad k_{31}(u)&=k_{13}(-u;-\eta,-c_x^{(-)},c_y^{(-)},-c_z^{(-)}),\\[4pt]
k_{42}(u)&=k_{13}(u;\eta,c_x^{(-)},-c_y^{(-)},-c_z^{(-)}), &\quad k_{24}(u)&=k_{13}(-u;-\eta,-c_x^{(-)},-c_y^{(-)},c_z^{(-)}).
\end{alignedat}
\end{equation}
\endgroup

Some remarks are in order. It is easy to check that the K-matrix $\mathbb{K}^{-}(u)$ given by (\ref{K-matrix-1})-(\ref{K-matrix-elements-1}) satisfies the very properties:
\bea
&&\mathbb{K}^-(0)=\frac{\s(\eta)}{\s(2\eta)}\,\Delta_1(\frac{1}{4})\times {\rm id},\label{Intial-K-matrix-1}\\
&&\mathbb{K}^-(u)\,\mathbb{K}^-(-u)=\frac{\s(2u-\eta)\,\s(2u+\eta)}{\s(2u-2\eta)\s(2u+2\eta)}\Delta_1(u-\frac{1}{4})\,\Delta_1(u+\frac{1}{4})\times {\rm id},\label{Unitarty-K-matrix-1}
\eea
where the functions $\Delta_1(u)$ will later be  given by (\ref{Delta-Function-1})-(\ref{Delta-Function-2}) in the next \textcolor{black}{section}. The above property (\ref{Intial-K-matrix-1}) of the K-matrix $\mathbb{K}^{-}(u)$ is \textcolor{black}{crucial} for constructing the local nearest neighbour (NN) interaction Hamiltonian such as (\ref{ham-1})-(\ref{ham-2}). Moreover, the property (\ref{Unitarty-K-matrix-1}) will play an important role in constructing the Bethe ansatz solution
of the transfer matrix (\ref{trans-open}) via the off-diagonal Bethe ansatz method \cite{Wan15}.

In this paper we also  consider the K-matrix $\mathbb{K}^{+}(u)$ which is some solution to the dual RE (\ref{DRE-1}), which can be given as
\bea
\mathbb{K}^+(u)=\lt.\mathbb{K}^-(-u-\eta)\rt|_{\{c^{(-)}_l\}\rightarrow \{c^{(+)}_l\}}. \label{DK-matrix-1}
\eea
The K-matrix $\mathbb{K}^{+}(u)$ generally has the non-vanishing off-diagonal matrix elements and  $3$ free boundary parameters: $\{c^{(+)}_l,\,l=x,y,z\}$ which are generally independent \textcolor{black}{of} those $\{c^{(-)}_l,\,l=x,y,z\}$ related to the K-matrix $\mathbb{K}^{-}(u)$ in (\ref{K-matrix-1})-(\ref{K-matrix-elements-remaining}).

The transfer matrix $\tau(u)$ of the open elliptic $D^{(2)}_2$ spin chain with the integrable off-diagonal  boundary terms which are related to the K-matrices (\ref{K-matrix-1})-(\ref{K-matrix-elements-1}) and (\ref{DK-matrix-1}) can be constructed as \cite{yb}
 \begin{eqnarray}
 \tau(u)=tr_{\hollow{0}}\lt\{\mathbb{K}^{+}_{\hollow{0}}(u)\,\mathbb{T}_{\hollow{0}}(u)\,\mathbb{K}^{-}_{\hollow{0}}(u)\,\hat{\mathbb{T}}_{\hollow{0}}(u)\rt\},\label{trans-open}
 \end{eqnarray}
 $tr_{\hollow{0}}$ denotes trace over the
``auxiliary space" $\hollow{0}$. The Hamiltonian with the nearest neighbour  interaction with the integrable boundary terms described by the K-matrices  can be given \textcolor{black}{\cite{yb, Sky88}}
\begin{eqnarray}
H&=&\frac{\Theta_0}{2}\lt.\frac{\partial}{\partial u}\ln\tau(u)\rt|_{u=0}-
\frac{\Theta_0tr_{\hollow{0}}\lt\{{\mathbb{K}^{+}_{\hollow{0}}}'(0)\rt\}}{2\,tr_{\hollow{0}}\lt\{\mathbb{K}^{+}_{\hollow{0}}(0)\rt\}}\nonumber\\[6pt]
&\hspace{-12pt}=&\hspace{-8pt}\sum_{\hollow{j}=1}^{\hollow{N-1}}h_{\hollow{j},\,\hollow{j+1}}+
\frac{\s(2\eta)\,\Theta_0}{2\s(\eta)\Delta_1(\frac{1}{4})}{\mathbb{K}^-_{\hollow{1}}}'(0)+{\color{black}\def\hollow#1{\text{\textcolor{white}{\contour{black}{#1}}}}%
\frac{\Theta_0}{2}\left.\frac{\partial}{\partial u}
\ln\!\left[
\frac{\operatorname{tr}_{\hollow{0}}\!\left\{
\mathbb K^+_{\hollow{0}}(u)
\mathbb R_{\hollow{0},\hollow{N}}(u)
\mathbb R_{\hollow{N},\hollow{0}}(u)
\right\}}
{\operatorname{tr}_{\hollow{0}}\mathbb K^+_{\hollow{0}}(u)}
\right]\right|_{u=0}},\qquad\label{ham-1}
\end{eqnarray}
where ${\mathbb{K}^{\pm}_{\hollow{0}}}'(0)$  are
\bea
{\mathbb{K}^{\pm}_{\hollow{0}}}'(0)=\lt.\frac{\partial}{\partial u}\mathbb{K}^{\pm}_{\hollow{0}}(u)\rt|_{u=0}.\nonumber
\eea
and the constant $\Theta_0$ is given in (\ref{Int-R}) and the bulk NN interaction term $h_{\hollow{j},\,\hollow{j+1}}$ is given by the R-matrix $\mathbb{R}(u)$
\bea
&&h_{\hollow{j},\,\hollow{j+1}}=
\frac{\partial}{\partial u}\lt.\check{\mathbb{R}}_{\hollow{j},\,\hollow{j+1}}(u)\right|_{u=0}=\frac{\partial}{\partial u}\lt\{\mathbb{P}_{\hollow{j},\,\hollow{j+1}}\mathbb{R}_{\hollow{j},\,\hollow{j+1}}(u)\right\}\lt.\right|_{u=0}.\label{ham-2}
\eea
The QYBE (\ref{QYB}), the RE (\ref{RE-1}) and its dual (\ref{DRE-1})  ensure
the fact that the transfer matrices with different spectral
parameters commute with each other \cite{Sky88}: $[\tau(u),\,\tau(v)]=0$.
Then $\tau(u)$ serves as the generating functional of the conserved
quantities of the corresponding system, which guarantees the
integrability of the open elliptic $D^{(2)}_2$ spin chain  described by the Hamiltonian (\ref{ham-1}) with the NN interaction  and integrable boundary terms. The aim of this paper focuses on the exact solution of eigenvalues of the transfer matrix (\ref{trans-open}) (including the Hamiltonian (\ref{ham-1})-(\ref{ham-2})).


\section{Factorization of the R-matrix and K-matrix}
\label{Factor}
\setcounter{equation}{0}
\subsection{Factorization of the R-matrix}

\textcolor{black}{Similarly to} the fact that the $D^{(2)}_2$ R-matrix \cite{Jim86} has been shown \textcolor{black}{\cite{Rob20, Mar99, Nep21, Fra12}} to be of the product form  of the trigonometric six-vertex R-matrix of the type \cite{Zvy01}  up to a similarity transformation, the elliptic R-matrix $\mathbb{R}(u)$ given by (\ref{r-matrix}) can be given in terms of the product form  of the  eight-vertex model R-matrix \cite{Qia26}. In order to exploit the factorization, it is very
convenient to replace each index $\hollow{j}$ in (\ref{Mon-1}) (which corresponds to a 4-dimensional vector space) by a pair of indices $(j, \bar{j})$ (each of which corresponds to a 2-dimensional vector space $\Cb^2$). Then the R-matrix $\mathbb{R}_{\hollow{1}\,\hollow{2}}(u)$ can be expressed in terms of the product form as
\bea
\mathbb{R}_{\hollow{1}\,\hollow{2}}(u)\equiv \mathbb{R}_{1\bar{1},\, 2\bar{2}}(u)=
R_{1\,\bar{2}}(u+\frac{1}{2})\,R_{1\,2}(u)\,R_{\bar{1}\,\bar{2}}(u)\,
R_{\bar{1}\,2}(u-\frac{1}{2}),\label{R-Factor}
\eea
where the eight-vertex model R-matrix $R(u)\in {\rm
End}(\Cb^2\otimes \Cb^2)$ is given by  \bea
R(u)=\lt(\begin{array}{llll}\bar{a}(u)&&&\bar{d}(u)\\&\bar{b}(u)&\bar{c}(u)&\\
&\bar{c}(u)&\bar{b}(u)&\\\bar{d}(u)&&&\bar{a}(u)\end{array}\rt), \label{r-matrix-B}
\eea
where the functions $\bar a(u)$, $\bar b(u)$, $\bar c(u)$ and $\bar d(u)$ are given by (\ref{K-matrix-weight-functions}).
In deriving the relation (\ref{R-Factor}), we have used the identities of elliptic functions listed in Appendix A.
In addition to  the quantum Yang-Baxter
equation (QYBE) \cite{ bax2, 2-baxter1-1,xyz2},
\begin{eqnarray}
R_{12}(u_1-u_2)R_{13}(u_1-u_3)R_{23}(u_2-u_3)=R_{23}(u_2-u_3)R_{13}(u_1-u_3)R_{12}(u_1-u_2),\label{QYB-B}
\end{eqnarray}
the R-matrix also satisfies the following properties:
\bea
&&\hspace{-1.5cm}\mbox{ Initial
condition}:\,R_{12}(0)= P_{12},\label{Int-R-B}\\
&&\hspace{-1.5cm}\mbox{ Unitarity
relation}:\,R_{12}(u)R_{21}(-u)= \rho_1(u)\times\,{\rm id},
\quad \rho_1(u)=-\frac{\s(u-\eta)\s(u+\eta)}{\s(\eta)\,\s(\eta)},\label{Unitarity-B}\\
&&\hspace{-1.5cm}\mbox{ Crossing
relation}:\,R_{12}(u)=V_1R_{12}^{t_2}(-u-\eta)V_1,\quad
V=-i\s^y,
\label{crossing-relation-B}\\
&&\hspace{-1.5cm}\mbox{ PT-symmetry}:\,R_{12}(u)=R_{21}(u)=R^{t_1\,t_2}_{12}(u),\label{PT}\\
&&\hspace{-1.5cm}\mbox{$Z_2$-symmetry}: \,
\qquad\s^i_1\s^i_2R_{1,2}(u)=R_{1,2}(u)\s^i_1\s^i_2,\quad
\mbox{for}\,\,
i=x,y,z.\label{Z2-sym}
\eea
Here $\{\s^i|i=x,y,z\}$ are the Pauli matrices, and $R_{21}(u)=P_{12}R_{12}(u)P_{12}$ with $P_{12}$ being
the usual permutation operator in the tensor space $\Cb^2\otimes \Cb^2$ (c.f. $\mathbb{P}_{\hollow{1}\,\hollow{2}}$, see (\ref{Int-R}) in the previous section. Moreover, the relation (\ref{R-Factor}) implies that $\mathbb{P}_{\hollow{1}\,\hollow{2}}=P_{1\,2}\,P_{\bar{1}\,\bar{2}} $) and $t_i$ denotes transposition in
the $i$-th space. The unitarity (\ref{Unitarity-B}) and crossing relation (\ref{crossing-relation-B}) lead to
the crossing-unitarity relation
\bea
R_{12}^{t_2}(u)\, R_{21}^{t_2}(-u-2\eta)=\rho_2(u)\times {\rm id},\quad
\rho_2(u)=-\frac{\s(u)\s(u+2\eta)}{\s(\eta)\,\s(\eta)}.\label{crosing-unitarity-B}
\eea
Here we also adopt the similar notations as those used in the tensor spaces of $\mathbb{V}$: for
any matrix $A\in {\rm End}(\Cb^2)$, $A_j$ is an embedding operator
in the tensor space $\Cb^2\otimes \Cb^2\otimes\cdots$, which acts
as $A$ on the $j$-th space and as identity on the other factor
spaces; $R_{i\,j}(u)$ is an embedding operator of R-matrix in the
tensor space, which acts as identity on the factor spaces except
for the $i$-th and $j$-th ones.

It is easy to check that the QYBE (\ref{QYB-B}) and the properties (\ref{Int-R-B}), (\ref{Unitarity-B}) and (\ref{crosing-unitarity-B}) of the eight-vertex R-matrix immediately give rise to
those (\ref{QYB})-(\ref{crosing-unitarity}) of
the elliptic $D^{(2)}_{2}$ R-matrix $\mathbb{R}(u)$ given by (\ref{r-matrix}).

\subsection{Factorization of the K-matrix}
The fact that the elliptic $D^{(2)}_2$ R-matrix $\mathbb{R}(u)$ can be expressed in terms of the product form of the $4$ eight-vertex R-matrices (\ref{R-Factor}) implies some factorization form of
the associated K-matrices (\ref{K-matrix-1})-(\ref{K-matrix-elements-1})  and (\ref{DK-matrix-1}). For this purpose, let us first introduce the K-matrices $K^{\pm}(u)$ associated with the eight-vertex R-matrix $R(u)$ given by (\ref{r-matrix-B}). The K-matrix $K^-(u)$ \textcolor{black}{satisfies} the associated RE
\bea
R_{1\,2}(u-v)\,K^-_1(u)\,R_{2\,1}(u+v)\,K^-_2(v)=K^-_2(v)\,R_{1\,2}(u+v)\,K^-_1(u)\,R_{2\,1}(u-v),\label{RE-1-B}
\eea
and $K^+(u)$ satisfies its dual equation
\bea
R_{1\,2}(v\hspace{-0.08truecm}-\hspace{-0.08truecm}u)K^+_1(u)
R_{2\,1}(\hspace{-0.08truecm}-\hspace{-0.08truecm}u\hspace{-0.08truecm}-\hspace{-0.08truecm}v\hspace{-0.08truecm}-\hspace{-0.08truecm}2\eta)
K^+_2(v)=K^+_2(v)R_{1\,2}(\hspace{-0.08truecm}-\hspace{-0.08truecm}u\hspace{-0.08truecm}-\hspace{-0.08truecm}v\hspace{-0.08truecm}-\hspace{-0.08truecm}2\eta)
K^+_1(u)R_{2\,1}(v\hspace{-0.08truecm}-\hspace{-0.08truecm}u).\label{DRE-1-B}
\eea
The general solution of the RE (\ref{RE-1-B}) was studied in \cite{Hou93, Veg94, Ina94, Hou95}. Here we adopt the solution obtained in \cite{Hou95} and in the parameterization \cite{Yan06}, namely,
\bea
K^{-}(u)&=&\hspace{-0.2cm}\frac{\s(2u)}{2\s(u)}\lt\{{\rm id}\hspace{-0.1cm}
+\hspace{-0.1cm} \frac{c^{(-)}_x\s(u)e^{-i\pi
u}}{\s(u+\frac{\tau}{2})}\s^x\hspace{-0.1truecm}
+\hspace{-0.1cm}\frac{c^{(-)}_y\s(u)e^{-i\pi
u}}{\s(u+\frac{1+\tau}{2})}\s^y  \hspace{-0.1cm}+ \hspace{-0.1cm}
\frac{c^{(-)}_z\s(u)}{\s(u+\frac{1}{2})}\s^z
\rt\},\label{K-matrix1-B}
\eea where the 3 boundary parameters $\{c^{(-)}_l|l=x,y,z\}$ given in (\ref{K-matrix-1})-(\ref{K-matrix-elements-remaining}) can be  re-parameterized
in terms of new boundary parameters $\{\a^{(-)}_l|l=1,2,3\}$ for convenience \cite{Yan06} as follows:
\bea c^{(-)}_x&=&e^{-i\pi(\sum_l\a^{(-)}_l-\frac{\tau}{2})}
\prod_{l=1}^3\frac{\s(\a^{(-)}_l-\frac{\tau}{2})}
{\s(\a^{(-)}_l)}, \quad  c^{(-)}_z=
\prod_{l=1}^3\frac{\s(\a^{(-)}_l-\frac{1}{2})}
{\s(\a^{(-)}_l)},\label{K-matrix-elements-0-B}\\
c^{(-)}_y&=&e^{-i\pi(\sum_l\a^{(-)}_l-\frac{1}{2}-\frac{\tau}{2})}
\prod_{l=1}^3\frac{\s(\a^{(-)}_l-\frac{1}{2}-\frac{\tau}{2})}
{\s(\a^{(-)}_l)}.\label{K-matrix-elements-1-B}\eea
The K-matrix $K^+(u)$ can be given
\bea
K^{+}(u)&=&\hspace{-0.2cm}\lt.K^-(-u-\eta)\rt|_{\{c^{(-)}_l\}\rightarrow
\{c^{(+)}_l\}},\label{K-matrix2-B}
\eea
where the 3 boundary parameters $\{c^{(+)}_l|l=x,y,z\}$ are the same as those in (\ref{DK-matrix-1}), which can also be re-parameterized in terms of
3 new parameters $\{\a^{(+)}_l|l=1,2,3,\}$ similar as those relations (\ref{K-matrix-elements-0-B})-(\ref{K-matrix-elements-1-B}) for convenience \cite{Yan06}.
The K-matrix $K^-(u)$ associated with the eight-vertex R-matrix given by (\ref{K-matrix1-B}) enjoys the properties \cite{Yan06}
\bea
&&K^-(0)={\rm id},\quad K^-(u)\,K^-(-u)=\Delta_1(u)\times {\rm id},\label{Delta-Function-1}\\[2pt]
&&\Delta_1(u)=\prod_{l=1}^3\frac{\s(\a^{(-)}_l+u)\s(\a^{(-)}_l-u)}{\s(\a^{(-)}_l)\s(\a^{(-)}_l)}. \label{Delta-Function-2}
\eea

Direct calculation shows that the K-matrices $\mathbb{K}^{\pm}$ (\ref{K-matrix-1}\textcolor{black}{)}-(\ref{K-matrix-elements-1}) and (\ref{DK-matrix-1}) of the elliptic $D^{(2)}_2$ model obtained in the previous section can \textcolor{black}{be}
expressed in terms of the K-matrices $K^{\pm}(u)$ (\ref{K-matrix1-B})-(\ref{K-matrix2-B}) of the eight-vertex model. Namely,
\bea
&&\mathbb{K}^-_{\hollow{1}}(u)\equiv \mathbb{K}^-_{1\,\bar{1}}(u)=\frac{\s(\eta)}{\s(2u+2\eta)}\,K^-_1(u+\frac{1}{4})\,R_{\bar{1}\,1}(2u)\,K^-_{\bar{1}}(u-\frac{1}{4})\,P_{1\,\bar{1}},\label{K-matrix-2}\\[6pt]
&&\mathbb{K}^+_{\hollow{1}}(u)\equiv \mathbb{K}^+_{1\,\bar{1}}(u)=-\frac{\s(\eta)}{\s(2u)}\,K^+_1(u-\frac{1}{4})\,R_{\bar{1}\,1}(-2u-2\eta)\,K^+_{\bar{1}}(u+\frac{1}{4})\,P_{1\,\bar{1}}.\label{DK-matrix-2}
\eea
The above factorization form of the K-matrix $\mathbb{K}^-(u)$ and the properties (\ref{Delta-Function-1})-(\ref{Delta-Function-2}) of the K-matrix $K^-(u)$ allow us to show those (\ref{Intial-K-matrix-1})-(\ref{Unitarty-K-matrix-1}) of the K-matrix $\mathbb{K}^-(u)$.


\section{Exact solution of the open elliptic $D^{(2)}_2$ spin chain }
\label{Exact solution}
\setcounter{equation}{0}
Thanks to the product form (\ref{R-Factor}) of the R-matrix $\mathbb{R}(u)$, the monodromy matrices (\ref{Mon-1})-(\ref{Mon-2}) for the elliptic $D^{(2)}_2$ chain of length $N$
can be rewritten in terms of the eight-vertex R-matrix respectively, for the monodromy matrix $\mathbb{T}_{\hollow{0}}(u)$ as
\bea
\mathbb{T}_{\hollow{0}}(u)\hspace{-0.46truecm}&\equiv & \hspace{-0.46truecm}\mathbb{T}_{0\,\bar{0}}(u)=
\mathbb{R}_{0\bar{0},\,N\bar{N}}(u)\cdots\mathbb{R}_{0\bar{0},\,1\bar{1}}(u)\nonumber\\[6pt]
&\stackrel{(\ref{R-Factor})}{=}&\hspace{-0.26truecm}\lt(\hspace{-0.12truecm}R_{0\bar{N}}(u\hspace{-0.12truecm}+\hspace{-0.12truecm}\frac{1}{2})R_{0N}(u)R_{\bar{0}\bar{N}}(u)
R_{\bar{0}N}(u\hspace{-0.12truecm}-\hspace{-0.12truecm}\frac{1}{2})\hspace{-0.12truecm}\rt)\hspace{-0.12truecm}\cdots
\hspace{-0.12truecm}\lt(\hspace{-0.12truecm}R_{0\bar{1}}(u\hspace{-0.12truecm}+\hspace{-0.12truecm}\frac{1}{2})R_{01}(u)R_{\bar{0}\bar{1}}(u)
R_{\bar{0}1}(u\hspace{-0.12truecm}-\hspace{-0.12truecm}\frac{1}{2})\hspace{-0.12truecm}\rt)\nonumber\\[6pt]
&=&\hspace{-0.26truecm}\lt(\hspace{-0.12truecm}R_{0\bar{N}}(u+\frac{1}{4}+\frac{1}{4})\,R_{0N}(u+\frac{1}{4}-\frac{1}{4})\hspace{-0.12truecm}\rt)\cdots
\hspace{-0.12truecm}\lt(\hspace{-0.12truecm}R_{0\bar{1}}(u+\frac{1}{4}+\frac{1}{4})\,R_{01}(u+\frac{1}{4}-\frac{1}{4})\hspace{-0.12truecm}\rt)\nonumber\\[6pt]
&&\quad\times \lt(\hspace{-0.12truecm}R_{\bar{0}\bar{N}}(u\hspace{-0.12truecm}-\hspace{-0.12truecm}\frac{1}{4}\hspace{-0.12truecm}+\hspace{-0.12truecm}\frac{1}{4})\,
R_{\bar{0}N}(u\hspace{-0.12truecm}-\hspace{-0.12truecm}\frac{1}{4}\hspace{-0.12truecm}-\hspace{-0.12truecm}\frac{1}{4})\hspace{-0.12truecm}\rt)\hspace{-0.12truecm}\cdots
\hspace{-0.12truecm}\lt(\hspace{-0.12truecm}R_{\bar{0}\bar{1}}(u\hspace{-0.12truecm}-\hspace{-0.12truecm}\frac{1}{4}\hspace{-0.12truecm}+\hspace{-0.12truecm}\frac{1}{4})\,
R_{\bar{0}1}(u\hspace{-0.12truecm}-\hspace{-0.12truecm}\frac{1}{4}\hspace{-0.12truecm}-\hspace{-0.12truecm}\frac{1}{4})\hspace{-0.12truecm}\rt)\nonumber\\[6pt]
&\stackrel{{\rm def}}{=}&T_{0}(u+\frac{1}{4};\{\frac{1}{4},-\frac{1}{4}\})\,\,T_{\bar{0}}(u-\frac{1}{4};\{\frac{1}{4},-\frac{1}{4}\}),\label{Mon-3}
\eea
and for  the monodromy matrix $\hat{\mathbb{T}}_{\hollow{0}}(u)$ as
\bea
\hat{\mathbb{T}}_{\hollow{0}}(u)\hspace{-0.46truecm}&\equiv & \hspace{-0.46truecm}\hat{\mathbb{T}}_{0\,\bar{0}}(u)=
\mathbb{R}_{1\bar{1}\,0\bar{0}}(u)\cdots\mathbb{R}_{N\bar{N},\,0\bar{0}}(u)\nonumber\\[6pt]
&\stackrel{(\ref{R-Factor})}{=}&\hspace{-0.26truecm}\lt(\hspace{-0.12truecm}R_{1\bar{0}}(u\hspace{-0.12truecm}+\hspace{-0.12truecm}\frac{1}{2})R_{10}(u)R_{\bar{1}\bar{0}}(u)
R_{\bar{1}0}(u\hspace{-0.12truecm}-\hspace{-0.12truecm}\frac{1}{2})\hspace{-0.12truecm}\rt)\hspace{-0.12truecm}\cdots
\hspace{-0.12truecm}\lt(\hspace{-0.12truecm}R_{N\bar{0}}(u\hspace{-0.12truecm}+\hspace{-0.12truecm}\frac{1}{2})R_{N0}(u)R_{\bar{N}\bar{0}}(u)
R_{\bar{N}0}(u\hspace{-0.12truecm}-\hspace{-0.12truecm}\frac{1}{2})\hspace{-0.12truecm}\rt)\nonumber\\[6pt]
&=&\hspace{-0.26truecm}\lt(\hspace{-0.12truecm}R_{1\bar{0}}(u\hspace{-0.12truecm}+\hspace{-0.12truecm}\frac{1}{2})R_{\bar{1}\bar{0}}(u)R_{10}(u)
R_{\bar{1}0}(u\hspace{-0.12truecm}-\hspace{-0.12truecm}\frac{1}{2})\hspace{-0.12truecm}\rt)\hspace{-0.12truecm}\cdots
\hspace{-0.12truecm}\lt(\hspace{-0.12truecm}R_{N\bar{0}}(u\hspace{-0.12truecm}+\hspace{-0.12truecm}\frac{1}{2})R_{\bar{N}\bar{0}}(u)R_{N0}(u)
R_{\bar{N}0}(u\hspace{-0.12truecm}-\hspace{-0.12truecm}\frac{1}{2})\hspace{-0.12truecm}\rt)\nonumber\\[6pt]
&=&\hspace{-0.26truecm}\lt(\hspace{-0.12truecm}R_{1\bar{0}}(u+\frac{1}{4}+\frac{1}{4})\,R_{\bar{1}\bar{0}}(u+\frac{1}{4}-\frac{1}{4})\hspace{-0.12truecm}\rt)\cdots
\hspace{-0.12truecm}\lt(\hspace{-0.12truecm}R_{N\bar{0}}(u+\frac{1}{4}+\frac{1}{4})\,R_{\bar{N}\bar{0}}(u+\frac{1}{4}-\frac{1}{4})\hspace{-0.12truecm}\rt)\nonumber\\[6pt]
&&\quad\times \lt(\hspace{-0.12truecm}R_{10}(u\hspace{-0.12truecm}-\hspace{-0.12truecm}\frac{1}{4}\hspace{-0.12truecm}+\hspace{-0.12truecm}\frac{1}{4})\,
R_{\bar{1}0}(u\hspace{-0.12truecm}-\hspace{-0.12truecm}\frac{1}{4}\hspace{-0.12truecm}-\hspace{-0.12truecm}\frac{1}{4})\hspace{-0.12truecm}\rt)\hspace{-0.12truecm}\cdots
\hspace{-0.12truecm}\lt(\hspace{-0.12truecm}R_{N0}(u\hspace{-0.12truecm}-\hspace{-0.12truecm}\frac{1}{4}\hspace{-0.12truecm}+\hspace{-0.12truecm}\frac{1}{4})\,
R_{\bar{N}0}(u\hspace{-0.12truecm}-\hspace{-0.12truecm}\frac{1}{4}\hspace{-0.12truecm}-\hspace{-0.12truecm}\frac{1}{4})\hspace{-0.12truecm}\rt)\nonumber\\[6pt]
&\stackrel{{\rm def}}{=}&\hat{T}_{\bar{0}}(u+\frac{1}{4};\{\frac{1}{4},-\frac{1}{4}\})\,\,\hat{T}_{0}(u-\frac{1}{4};\{\frac{1}{4},-\frac{1}{4}\}),\label{Mon-4}
\eea
where the  resulting monodromy matrices $T_{i}(u;\{\frac{1}{4},-\frac{1}{4}\})$, $\hat{T}_{i}(u;\{\frac{1}{4},-\frac{1}{4}\})$  (with $i=0,\,\bar{0}$) of the staggered  eight-vertex chain of length $2N$ \textcolor{black}{are} defined by
\bea
\hspace{-0.8truecm}&&\hspace{-0.8truecm}T_{i}(u;\{\frac{1}{4},-\frac{1}{4}\})=\lt(R_{i\,\bar{N}}(u\hspace{-0.12truecm}+\hspace{-0.12truecm}\frac{1}{4})\,
R_{i\,N}(u\hspace{-0.12truecm}-\hspace{-0.12truecm}\frac{1}{4})\rt)\cdots
\lt(R_{i\,\bar{1}}(u\hspace{-0.12truecm}+\hspace{-0.12truecm}\frac{1}{4})\,
R_{i\,1}(u\hspace{-0.12truecm}-\hspace{-0.12truecm}\frac{1}{4})\rt),\quad i=0,\,\bar{0},\label{Mon-5}\\[6pt]
\hspace{-0.8truecm}&&\hspace{-0.8truecm}\hat{T}_{i}(u;\{\frac{1}{4},-\frac{1}{4}\})=\lt(R_{1\,i}(u\hspace{-0.12truecm}+\hspace{-0.12truecm}\frac{1}{4})\,
R_{\bar{1}\,i}(u\hspace{-0.12truecm}-\hspace{-0.12truecm}\frac{1}{4})\rt)\cdots
\lt(R_{N\,i}(u\hspace{-0.12truecm}+\hspace{-0.12truecm}\frac{1}{4})\,
R_{\bar{N}\,i}(u\hspace{-0.12truecm}-\hspace{-0.12truecm}\frac{1}{4})\rt),\quad i=0,\,\bar{0}.\label{Mon-6}
\eea
This implies that the transfer matrix $\tau(u)$ given by (\ref{trans-open}) of the open elliptic $D^{(2)}_2$ can be re-expressed in terms of the product form as
\begingroup\setlength{\arraycolsep}{1.5pt}
\bea
\tau(u)&=&tr_{\hollow{0}}\lt\{\mathbb{K}^{+}_{\hollow{0}}(u)\,\mathbb{T}_{\hollow{0}}(u)\,\mathbb{K}^{-}_{\hollow{0}}(u)\,\hat{\mathbb{T}}_{\hollow{0}}(u)\rt\}=
tr_{0\bar{0}}\lt\{\mathbb{K}^{+}_{0\bar{0}}(u)\,\mathbb{T}_{0\bar{0}}(u)\,\mathbb{K}^{-}_{0\bar{0}}(u)\,\hat{\mathbb{T}}_{0\bar{0}}(u)\rt\}\nonumber\\[6pt]
&\stackrel{(\ref{K-matrix-2})-(\ref{DK-matrix-2})}{=}&\hspace{-0.48truecm}\frac{1}{\rho_2(2u)}tr_{0\bar{0}}\hspace{-0.08truecm}\lt\{\hspace{-0.08truecm}R_{0\bar{0}}^{t_0}(2u)
R_{\bar{0}0}^{t_0}(\hspace{-0.08truecm}-\hspace{-0.08truecm}2u\hspace{-0.08truecm}-\hspace{-0.08truecm}2\eta)
K_{\bar{0}}^+(u\hspace{-0.08truecm}+\hspace{-0.08truecm}\frac{1}{4})\mathcal{J}^-_{\bar{0}}(u\hspace{-0.08truecm}+\hspace{-0.08truecm}\frac{1}{4})
\lt(\hspace{-0.18truecm}\mathcal{J}^-_0(u\hspace{-0.08truecm}-\hspace{-0.08truecm}\frac{1}{4})K^+_0(u\hspace{-0.08truecm}-\hspace{-0.08truecm}\frac{1}{4})\hspace{-0.08truecm}\rt)^{t_0}\hspace{-0.08truecm}
\rt\} \nonumber\\[6pt]
&\stackrel{(\ref{crosing-unitarity-B})}{=}& tr_{0\bar{0}}\lt\{\lt(K_{\bar{0}}^+(u+\frac{1}{4})\mathcal{J}^-_{\bar{0}}(u+\frac{1}{4})\rt)
\lt(\mathcal{J}^-_0(u-\frac{1}{4})K^+_0(u-\frac{1}{4})\rt)^{t_0}\rt\}\nonumber\\[6pt]
&\stackrel{{\rm def}}{=}&t(u+\frac{1}{4};\{\frac{1}{4},\,-\frac{1}{4}\})\,t(u-\frac{1}{4};\{\frac{1}{4},\,-\frac{1}{4}\}).\label{trans-open-factor}
\eea\endgroup
Here we have introduced the double row monodromy matrix $\mathcal{J}^-(u)$ and  the transfer matrix of the staggered eight-vertex chain of length $2N$ is given by
\bea
\hspace{-0.6truecm}&&\hspace{-0.6truecm}\mathcal{J}^-_{i}(u)=T_{i}(u;\{\frac{1}{4},-\frac{1}{4}\})\,K^-_i(u)\,\hat{T}_i(u;\{\frac{1}{4},-\frac{1}{4}\}),\quad i=0,\,\bar{0},\\[6pt]
\hspace{-0.6truecm}&&\hspace{-0.6truecm}t(u;\{\frac{1}{4},\,\hspace{-0.08truecm}-\frac{1}{4}\})\hspace{-0.08truecm}=\hspace{-0.08truecm}tr_{0}\hspace{-0.08truecm}
\lt\{\hspace{-0.08truecm}K^+_0(u)\mathcal{J}^-_{0}(u)\hspace{-0.08truecm}\rt\}\hspace{-0.08truecm}\equiv \hspace{-0.08truecm}
tr_{0}\lt\{K^+_0(u)T_0(u;\{\frac{1}{4},\hspace{-0.08truecm}-\frac{1}{4}\})
K^-_0(u)\hat{T}_0(u;\{\frac{1}{4},\hspace{-0.08truecm}-\frac{1}{4}\})\rt\}.\label{trans-open-8}
\eea
In deriving the second equality of (\ref{trans-open-factor}) we have used the very relation between the monodromy matrices (\ref{Mon-5})-(\ref{Mon-6})
\bea
T_0(u;\{\frac{1}{4},-\frac{1}{4}\})\,R_{0\,\bar{0}}(u+v)\,\hat{T}_{\bar{0}}(v;\{\frac{1}{4},-\frac{1}{4}\})=\hat{T}_{\bar{0}}(v;\{\frac{1}{4},-\frac{1}{4}\})\,
R_{0\,\bar{0}}(u+v)\,T_0(u;\{\frac{1}{4},-\frac{1}{4}\}).\nonumber
\eea

Since the fact that the transfer matrices $\tau(u)$ and $t(u;\{\frac{1}{4},\,-\frac{1}{4}\})$ commute with each other with different spectrum parameters, namely,
\bea
[\tau(u),\,\tau(v)]=[\tau(u),\,t(v;\{\frac{1}{4},\,-\frac{1}{4}\})]=[t(u;\{\frac{1}{4},\,-\frac{1}{4}\}),\,t(v;\{\frac{1}{4},\,-\frac{1}{4}\})]=0,
\eea
they may share common eigenstates. Let $|\Phi\rangle$ be a common eigenstate, and $\Lambda(u)$, $\bar{\Lambda}(u)$ be the corresponding eigenvalues, namely,
\bea
\tau(u)\,|\Phi\rangle=\Lambda(u)\,|\Phi\rangle,\quad t(u;\{\frac{1}{4},\,-\frac{1}{4}\})\,|\Phi\rangle=\bar{\Lambda}(u)|\Phi\rangle.
\eea
The relation (\ref{trans-open-factor}) leads to that
\bea
\Lambda(u)=\bar{\Lambda}(u+\frac{1}{4})\,\bar{\Lambda}(u-\frac{1}{4}),\label{eigenvaules}
\eea
where the function $\rho_2(u)$ is given in (\ref{crosing-unitarity-B}).

The expressions (\ref{Mon-5})-(\ref{Mon-6}) and (\ref{trans-open-8}) imply that the transfer matrix $t(u;\{\frac{1}{4},\,-\frac{1}{4}\})$ is nothing but the transfer matrix of
the inhomogeneous open XYZ spin-$\frac{1}{2}$ chain with the most general integrable boundary terms \cite{Cao13} and the staggered inhomogeneous parameters $\{\frac{1}{4},\,-\frac{1}{4}\}$ of the length $2N$.
The associated eigenvalues can \textcolor{black}{be} expressed in terms of a T-Q relation by the off-diagonal Bethe ansatz method \cite{Wan15}. Namely, an eigenvalue $\bar{\Lambda}(u)$ of the transfer matrix $t(u;\{\frac{1}{4},\,-\frac{1}{4}\})$ given by (\ref{trans-open-8}) can be expressed  in terms of an inhomogeneous T-Q relation
\bea
\bar{\Lambda}(u)&=&a(u)\frac{\s(u-\mu_0-\eta)}{\s(u+\mu_0+\eta)}\frac{Q(u-\eta)}{Q(u)}+d(u)\frac{\s(u+\mu_0+2\eta)}{\s(u-\mu_0)}\frac{Q(u+\eta)}{Q(u)}\nonumber\\[6pt]
&&\quad\hspace{-0.12truecm}+\hspace{-0.12truecm}\lt[\hspace{-0.08truecm}\prod_{\g=\pm}\hspace{-0.08truecm}\prod_{l=1}^3\hspace{-0.08truecm}
\frac{\s(\hspace{-0.06truecm}\mu_0\hspace{-0.08truecm}+\hspace{-0.08truecm}\a^{(\g)}_l\hspace{-0.08truecm}+\hspace{-0.08truecm}\eta\hspace{-0.06truecm})}{\s(\a^{(\g)}_l)}\hspace{-0.08truecm}\rt]\hspace{-0.2truecm}
\frac{\s(2u)\s(2u\hspace{-0.08truecm}+\hspace{-0.08truecm}2\eta)}{\s(\hspace{-0.06truecm}u\hspace{-0.08truecm}-\hspace{-0.08truecm}\mu_0\hspace{-0.06truecm})
\s(\hspace{-0.06truecm}u\hspace{-0.08truecm}+\hspace{-0.08truecm}\mu_0\hspace{-0.08truecm}+\hspace{-0.08truecm}\eta\hspace{-0.06truecm})}
\frac{Q(\hspace{-0.08truecm}\mu_0\hspace{-0.08truecm}+\hspace{-0.08truecm}\eta\hspace{-0.06truecm})A(u)}{Q(u)A(\mu_0)}A(\hspace{-0.08truecm}-\hspace{-0.08truecm}u\hspace{-0.08truecm}-\hspace{-0.08truecm}\eta),\label{T-Q-1}
\eea
where the constant $\mu_0$ is
\bea
2\mu_0=-(2N+3)\eta-\sum_{\g=\pm}\sum_{l=1}^3\a^{(\g)}_l.\label{mu}
\eea
The functions $a(u)$, $d(u)$, $A(u)$ and $Q(u)$ are given by
\bea
&&a(u)=-\frac{\s(2u+2\eta)}{\s(2u+\eta)}\prod_{\g=\pm}\prod_{l=1}^3\frac{\s(u-\a^{(\g)}_l)}{\s(\a^{(\g)}_{l})}A(u),\label{T-Q-2}\\[6pt]
&&d(u)=a(-u-\eta)=-\frac{\s(2u)}{\s(2u+\eta)}\prod_{\g=\pm}\prod_{l=1}^3\frac{\s(u+\a^{(\g)}_l+\eta)}{\s(\a^{(\g)}_{l})}A(-u-\eta),\label{T-Q-3}\\[6pt]
&&A(u)=\frac{\s^{2N}(u+\frac{1}{4}+\eta)\,\s^{2N}(u-\frac{1}{4}+\eta)}{\s^{2N}(\eta)\,\,\s^{2N}(\eta)},\label{T-Q-4}\\[6pt] &&Q(u)=\prod_{j=1}^{2N}\frac{\s(u-\lambda_j)\s(u+\lambda_j+\eta)}{\s(\eta)\,\s(\eta)}.\label{T-Q-5}
\eea
The $2N$ parameters  $\{\lambda_j|j=1,\cdots,2N\}$ (i.e. the roots of $Q(u)$-function) have to satisfy the associated Bethe ansatz equations (BAEs)
\bea
\hspace{-1.2truecm}&&\hspace{-1.2truecm}\frac{\s(\lambda_j-\mu_0)\s(\lambda_j-\mu_0-\eta)}{\s(\lambda_j+\mu_0+\eta)\s(\lambda_j+\mu_0+2\eta)}\frac{a(\lambda_j)}{d(\lambda_j)}\frac{Q(\lambda_j-\eta)}{Q(\lambda_j+\eta)}+1
\nonumber\\[6pt]
\hspace{-0.42truecm}&&\hspace{-0.42truecm}\quad=\frac{\s(2\lambda_j+\eta)\s(2\lambda_j+2\eta)}{\s(\lambda_j+\mu_0+\eta)\s(\lambda_j+\mu_0+2\eta)}\prod_{\g=\pm}\prod_{l=1}^3
\frac{\s(\mu_0+\a^{(\g)}_l+\eta)}{\s(\lambda_j+\a^{(\g)}_l+\eta)}
\frac{A(\lambda_j)}{A(\mu_0)}\frac{Q(\mu_0+\eta)}{Q(\lambda_j+\eta)},\nonumber\\[6pt]
&&\quad\quad j=1,\cdots,2N,\label{BAE-1}
\eea
where  the constant $\mu_0$ and the functions $a(u)$, $d(u)$, $A(u)$ and $Q(u)$ are given by (\ref{mu})-(\ref{T-Q-5}).
The detailed proof of (\ref{T-Q-1})-(\ref{BAE-1}) will be  given in Appendix B.

Finally eigenvalues of the transfer matrix (\ref{trans-open}) of the open elliptic $D^{(2)}_2$ spin chain with the integrable boundary terms described by the off-diagonal matrix elements K-matrices (\ref{K-matrix-1})-(\ref{K-matrix-elements-1}) and (\ref{DK-matrix-1}), which have 6 free boundary parameters $\{\a^{(\g)}_l|\g=\pm,\,l=1,2,3\}$, can be obtained via the relation (\ref{eigenvaules}).
Hence eigenvalue $E$ of the
Hamiltonian (\ref{ham-1})-(\ref{ham-2}) can \textcolor{black}{be} expressed as
\bea
E=\frac{\Theta_0}{2}\lt\{\lt.\frac{\partial}{\partial u}\ln \bar{\Lambda}(u+\frac{1}{4})\rt|_{u=0}
+\lt.\frac{\partial}{\partial u}\ln \bar{\Lambda}(u-\frac{1}{4})\rt|_{u=0}\rt\}
-\frac{\Theta_0tr_{\hollow{0}}\lt\{{\mathbb{K}^{+}_{\hollow{0}}}'(0)\rt\}}{2\,tr_{\hollow{0}}\lt\{\mathbb{K}^{+}_{\hollow{0}}(0)\rt\}},\label{Eigenvalue}
\eea
where eigenvalue $\bar{\Lambda}(u)$ is given by its Bethe ansatz solution (\ref{T-Q-1})-(\ref{BAE-1}).

\begingroup\color{black}
For $N=2$, the Bethe ansatz solution (\ref{T-Q-1})--(\ref{BAE-1}),
together with the energy formula (\ref{Eigenvalue}), reproduces all $16$
eigenvalues obtained by exact diagonalization of the Hamiltonian
(\ref{ham-1})--(\ref{ham-2}). The corresponding Bethe roots and energies
are listed in Table~\ref{tab:BA-N2}. Here we choose
$\tau=0.83i$, $\eta=0.17i$,
$(\alpha_1^{(-)},\alpha_2^{(-)},\alpha_3^{(-)})
=(0.12i,\,0.5+0.24i,\,0.33+0.415i)$ and
$(\alpha_1^{(+)},\alpha_2^{(+)},\alpha_3^{(+)})
=(0.16i,\,0.5+0.27i,\,0.37+0.415i)$. For the above special choices of $\tau$, $\eta$ and the boundary parameters $\{\a^{(\pm)}_l|l=1,2,3\}$, the resulting
Hamiltonian $H$ defined in (\ref{ham-1}) becomes $H=-iH_{\mathrm{phys}}$, where  $H_{\mathrm{phys}}$ is a Hermitian one and its eigenvalues are denoted by $E_{\mathrm{phys}}$.
\par\endgroup

\clearpage
\begin{table}[!t]
\centering
\caption{Bethe roots and energies for $N=2$. Here $E_{\mathrm{phys}}=iE$
is the eigenvalue of the Hermitian Hamiltonian $iH$.}
\label{tab:BA-N2}
\vspace{8pt}
\begingroup
\setlength{\tabcolsep}{3.5pt}
\renewcommand{\arraystretch}{1.45}
\fontsize{9}{12}\selectfont
\begin{tabular*}{\textwidth}{@{\extracolsep{\fill}}rccccc@{}}
\toprule
$n$ & $\lambda_1$ & $\lambda_2$ & $\lambda_3$ & $\lambda_4$ & $E_{\mathrm{phys}}$ \\
\midrule
1 & $-0.299368+0.360072i$ & $-0.292877-0.096532i$ & $-0.206965-0.096675i$ & $-0.006055-0.359655i$ & $-47.28877922$ \\
2 & $-0.423428-0.331319i$ & $-0.249873-0.087437i$ & $-0.174890-0.402810i$ & $0.022900+0.097197i$ & $15.64317482$ \\
3 & $-0.450375-0.316340i$ & $-0.254575-0.086493i$ & $-0.210164-0.383014i$ & $-0.026204-0.314578i$ & $19.84769689$ \\
4 & $-0.326342-0.386934i$ & $-0.242981-0.084756i$ & $-0.181894-0.378010i$ & $-0.001033+0.069683i$ & $20.00801030$ \\
5 & $-0.306447-0.088658i$ & $-0.298638+0.400083i$ & $-0.157587-0.330292i$ & $-0.024455+0.074805i$ & $51.61187079$ \\
6 & $-0.468153-0.325065i$ & $-0.238812-0.361011i$ & $-0.186776-0.084000i$ & $-0.036535-0.337753i$ & $60.54499655$ \\
7 & $-0.368065-0.320668i$ & $-0.322426-0.079051i$ & $-0.180064-0.396893i$ & $0.010144+0.096376i$ & $63.49118912$ \\
8 & $-0.295540+0.374883i$ & $-0.250456-0.209524i$ & $-0.250435-0.038874i$ & $-0.012326-0.346437i$ & $65.13807070$ \\
9 & $-0.440352-0.338964i$ & $-0.174962-0.075276i$ & $-0.170703-0.368374i$ & $0.076423+0.126711i$ & $66.79993354$ \\
10 & $-0.398260-0.287876i$ & $-0.333775-0.075504i$ & $-0.208590-0.389166i$ & $-0.018294-0.307667i$ & $71.51856827$ \\
11 & $-0.370027-0.378644i$ & $-0.154617-0.065957i$ & $-0.154262-0.388630i$ & $-0.078999-0.223226i$ & $74.68818190$ \\
12 & $-0.489007-0.335302i$ & $-0.288388-0.362246i$ & $-0.101423-0.289613i$ & $-0.053593+0.093262i$ & $127.94113298$ \\
13 & $-0.461895-0.351727i$ & $-0.082312-0.273921i$ & $0.065587-0.273847i$ & $0.247448+0.188781i$ & $128.89031092$ \\
14 & $-0.419641-0.384140i$ & $-0.224204-0.355357i$ & $-0.068364-0.265973i$ & $0.071196-0.283525i$ & $130.62286337$ \\
15 & $-0.353580-0.344266i$ & $-0.160071-0.359466i$ & $-0.007789+0.099166i$ & $0.468119-0.329395i$ & $130.83544439$ \\
16 & $-0.193835-0.367595i$ & $-0.003003-0.302964i$ & $0.371475+0.167906i$ & $0.454945-0.332492i$ & $134.57392920$ \\
\bottomrule
\end{tabular*}
\endgroup
\end{table}


\section{Conclusions}
\label{Con}

The  open elliptic  $D^{(2)}_2$ quantum spin chain with the integrable off-diagonal boundary terms which is described by the Hamiltonian (\ref{ham-1})-(\ref{ham-2}) has been studied
in the framework of the off-diagonal Bethe ansatz method. The off-diagonal K-matrices $\mathbb{K}^{\pm}(u)$ given by (\ref{K-matrix-1})-(\ref{K-matrix-elements-1}) and (\ref{DK-matrix-1}) generally cannot
be diagonalized simultaneously, however, they can be rewritten \textcolor{black}{in the factorized forms} (\ref{K-matrix-2})-(\ref{DK-matrix-2}), which allows us to re-express the transfer matrix defined by (\ref{trans-open}) in terms of the product form (\ref{trans-open-factor}). Hence we can  give the exact solution of the model, which can be expressed in terms of
an  inhomogeneous T-Q relation (\ref{T-Q-1})-(\ref{T-Q-5}). The associated BAEs are also given in (\ref{BAE-1}).

\section*{Acknowledgments}

The financial supports from National Program for Basic Research of
MOST (Grant No. 2021YFA1402104), National
Natural Science Foundation of China (Grant Nos. 12675004, 12675005, 12675006, 12647102, 12547107, 12434006,
12305005 and 12247103),
Major Basic Research Program of Natural Science of Shaanxi
Province (Grant Nos. 2021JCW-19 and 2017ZDJC-32), Strategic Priority Research
Program of the Chinese Academy of Sciences, and Double First-Class
University Construction Project of Northwest University are
gratefully acknowledged.

\section*{Appendix A: Identities of the elliptic functions }
\setcounter{equation}{0}
\renewcommand{\theequation}{A.\arabic{equation}}

In this appendix, we list some identities of the elliptic functions which have been
used in the derivations of the paper. The elliptic
functions defined by (\ref{Function-a-b})-(\ref{Function}) satisfy the identities:
\bea
\s(2u)&=&\frac{2\s(u)\s(u+\frac{1}{2})\s(u+\frac{\tau}{2})
\s(u-\frac{1}{2}-\frac{\tau}{2})}{\s(\frac{1}{2})\s(\frac{\tau}{2})
\s(-\frac{1}{2}-\frac{\tau}{2})},\label{Identity-f-1}\\[6pt]
\frac{\s(u)}{\s(\frac{\tau}{2})}&=&\frac{ \theta\lt[\begin{array}{l}
0\\\frac{1}{2}\end{array}\rt](u,2\tau)\,\,\theta\lt[\begin{array}{l}
\frac{1}{2}\\[2pt]\frac{1}{2}\end{array}\rt](u,2\tau)}
{\theta\lt[\begin{array}{l}
0\\\frac{1}{2}\end{array}\rt](\frac{\tau}{2},2\tau)\,\,
\theta\lt[\begin{array}{l}
\frac{1}{2}\\[2pt]\frac{1}{2}\end{array}\rt]
(\frac{\tau}{2},2\tau)},\label{Identity-f-2} \\[6pt]
\theta
\lt[\begin{array}{c}\frac{1}{2}\\[2pt]\frac{1}{2}\end{array}\rt]
(2u,2\tau)&=&\theta
\lt[\begin{array}{c}\frac{1}{2}\\[2pt]\frac{1}{2}\end{array}\rt]
(\tau,2\tau)\,\times\,\frac{\s(u)\s(u+\frac{1}{2})}
{\s(\frac{\tau}{2})\s(\frac{1}{2}+\frac{\tau}{2})},\label{Identity-f-3}\\[6pt]
\theta \lt[\begin{array}{c}0\\\frac{1}{2}\end{array}\rt]
(2u,2\tau)&=&\theta
\lt[\begin{array}{c}0\\\frac{1}{2}\end{array}\rt]
(0,2\tau)\,\times\,\frac{\s(u-\frac{\tau}{2})\s(u+\frac{1}{2}+\frac{\tau}{2})}
{\s(-\frac{\tau}{2})\s(\frac{1}{2}+\frac{\tau}{2})},\label{Identity-f-4}\\[6pt]
\sigma(u+\tau)&=&-e^{-2i\pi(u+\frac{\tau}{2})}\sigma(u),\quad
\sigma(u+1)=-\sigma(u).\label{Identity-f-5}
\eea
The
$\s$-function also satisfies the identity:
\bea
&&\s(u+x)\s(u-x)\s(v+y)\s(v-y)-\s(u+y)\s(u-y)\s(v+x)\s(v-x)\no\\
&&~~~~~~=\s(u+v)\s(u-v)\s(x+y)\s(x-y),\label{Identity-fuction}\eea which
has been useful in deriving equations in this paper.

\section*{Appendix B: T-Q relation of the open XYZ  chain}
\setcounter{equation}{0}
\renewcommand{\theequation}{B.\arabic{equation}}

In this appendix, following the method developed in \cite{Wan15}, we construct a T-Q relation of eigenvalue $\bar{\Lambda}(u)$ of the transfer
matrix $t(u)$ of the inhomogeneous \textcolor{black}{open} XYZ spin-$\frac{1}{2}$ chain. Let us introduce two monodromy matrices $T(u)$ and $\hat{T}(u)$ of inhomogeneous XYZ chain
with the length $L$ as
\bea
&&T(u)=R_{0L}(u-\theta_L)R_{0L-1}(u-\theta_{L-1})\cdots R_{01}(u-\theta_1),\quad \label{Mon-5-B}\\[6pt]
&&\hat{T}(u)=R_{10}(u+\theta_1)R_{20}(u+\theta_2)\cdots R_{L0}(u+\theta_L).\label{Mon-6-B}
\eea
where $\{\theta_j|j=1,\cdots,L\}$ are the inhomogeneous  parameters, and the R-matrix $R(u)$ is the eight-vertex R-matrix (\ref{r-matrix-B}). Then the transfer matrix $t(u)$
can be given \textcolor{black}{\cite{yb, Wan15, Cao13, Sky88}}
\bea
t_L(u)=tr_{0}\lt\{K^+_0(u)\,T_0(u)\,K^-_0(u)\,\hat{T}_0(u)\rt\},\label{trans-open-8-B}
\eea
where K-matrices $K^{\pm}(u)$ are the most general K-matrices with 6 free boundary parameters given by (\ref{K-matrix1-B})-(\ref{K-matrix-elements-1-B}) and (\ref{K-matrix2-B}) respectively. Following the
off-diagonal Bethe ansatz method proposed in \textcolor{black}{\cite{Wan15, Cao13}}, one can derive \textcolor{black}{that the} eigenvalue of the transfer matrix $t_L(u)$, denoted by $\bar{\Lambda}_L(u)$, satisfies
the properties
\bea
\hspace{-1.2truecm}&&\bar{\Lambda}_L(u+1)=\bar{\Lambda}_L(u),\,\,
\bar{\Lambda}_L(u+\tau)=e^{-2i\pi(L+3)(2u+\eta+\tau)}\,\bar{\Lambda}_L(u),\,\, \bar{\Lambda}_L(-u-\eta)=\bar{\Lambda}_L(u),\label{Eigen-Perio}\\[6pt]
\hspace{-1.2truecm}&&\bar{\Lambda}_L(\theta_j)\bar{\Lambda}_L(\theta_j-\eta)=\frac{\delta(\theta_j)\,\s(\eta)\,\s(\eta)}{\s(\eta-2\theta_j)\,\s(\eta+2\theta_j)},
\quad j=1,\ldots,L, \label{Eigen-Identity-8-1}\\[6pt]
\hspace{-1.2truecm}&&\bar{\Lambda}_L(0)=\frac{1}{2}tr(K^+(0))tr(K^-(0))\prod_{l=1}^L\frac{\s(\eta+\theta_l)\s(\eta-\theta_l)}{\s(\eta)\s(\eta)},\label{Eigen-8-0}\\[6pt]
\hspace{-1.2truecm}&&\bar{\Lambda}_L(\frac{1}{2})=\frac{1}{2}tr(K^+(\frac{1}{2})\s^z)tr(K^-(\frac{1}{2})\s^z)(-1)^L\prod_{l=1}^{\textcolor{black}{L}}\frac{\s(\eta+\frac{1}{2}+\theta_l)
\s(\eta-\frac{1}{2}-\theta_l)}{\s(\eta)\s(\eta)},\label{Eigen-8-1}\\[6pt]
\hspace{-1.2truecm}&&\bar{\Lambda}_{L}(\frac{\tau}{2})=\frac{1}{2}tr(K^+(\frac{\tau}{2})\s^x)tr(K^-(\frac{\tau}{2})\s^x)(-1)^{\textcolor{black}{L}}e^{-2\pi i\{\frac{\textcolor{black}{L}}{2}\eta-\sum_{j=1}^{\textcolor{black}{L}}\theta_j\}}\no\\[6pt]
\hspace{-1.2truecm}&&\quad\quad\quad\quad\times\prod_{l=1}^L\frac{\s(\eta+\frac{\tau}{2}+\theta_l)
\s(\eta-\frac{\tau}{2}-\theta_l)}{\s(\eta)\s(\eta)},\label{Eigen-8-2}\\[6pt]
\hspace{-1.2truecm}&&\bar{\Lambda}_L(\frac{1+\tau}{2})=\frac{1}{2}tr(K^+(\frac{1+\tau}{2})\s^y)tr(K^-(\frac{1+\tau}{2})\s^y)e^{-2\pi i\{\frac{L}{2}\eta-\sum_{j=1}^L\theta_j\}}(-1)^L\no\\[6pt]
\hspace{-1.2truecm}&&\quad\quad\quad\quad\times\prod_{l=1}^L\frac{\s(\eta+\frac{1+\tau}{2}+\theta_l)
\s(\eta-\frac{1+\tau}{2}-\theta_l)}{\s(\eta)\s(\eta)},\label{Eigen-8-3}
\eea
the function $\delta(u)$ is given by
\bea
\delta(u)&=&-\frac{\s(2u+2\eta)\s(2u-2\eta)}{\s(\eta)\,\s(\eta)}
\prod_{\g=\pm}\prod_{l=1}^3\frac{\s(u+\a^{(\g)}_l)\s(u-\a^{(\g)}_l)}
{\s(\a^{(\g)}_l)\s(\a^{(\g)}_l)}\no\\
&&\times\prod_{l=1}^L\frac{\s(u+\theta_l+\eta)\s(u+\theta_l-\eta)\s(u-\theta_l+\eta)\s(u-\theta_l-\eta)}
{\s(\eta)\s(\eta)\s(\eta)\s(\eta)}.
\eea
The analyticity of the R-matrix $R(u)$ given by (\ref{r-matrix-B}) and K-matrices $K^{\pm}(u)$ given by (\ref{K-matrix1-B})-(\ref{K-matrix2-B}) and independence
\textcolor{black}{of} $u$ of the eigenstate lead to that the eigenvalue $\Lambda(u)$
further possesses  the property
\bea
\bar{\Lambda}_L(u) \mbox{, as an entire
function of $u$, is an elliptic polynomial of degree
$2L+6$}.\label{Eigen-Anal-8}
\eea Therefore the values of $\bar{\Lambda}_L(u)$ at
generic $2L+6$ points in the fundamental domain of the elliptic
functions suffice to determine  the function uniquely. Actually, we
have already obtained the corresponding values of  $\L(u)$ at points
$u=0,\,\frac{1}{2},\,\frac{\tau}{2}$, as well as their crossing
points $-\eta,\, -\frac{1}{2}-\eta,\,-\frac{\tau}{2}-\eta$ via the
relation (\ref{Eigen-Perio}). With the help of the relation
(\ref{Eigen-Identity-8-1}), one can further obtain the values of
$\bar{\Lambda}_L(u)$ at other $2L$ points $\{\theta_j|j=1,\ldots,L\}$ and their
crossing points $\{-\theta_j-\eta|j=1,\ldots,L\}$.  Then we can
completely determine the eigenvalue function $\bar{\Lambda}_L(u)$. In this paper, we will adopt an alternative  inhomogeneous T-Q relation of eigenvalue $\bar{\Lambda}_L(u)$
(c.f. that of \cite{Cao13}, which is actually equivalent to each other). Namely, eigenvalue $\bar{\Lambda}_L(u)$ is given by the inhomogeneous T-Q relation
\bea
\bar{\Lambda}_L(u)&=&a_L(u)\frac{\s(u-\mu_0-\eta)}{\s(u+\mu_0+\eta)}\frac{Q_L(u-\eta)}{Q_L(u)}+d_L(u)\frac{\s(u+\mu_0+2\eta)}{\s(u-\mu_0)}\frac{Q_L(u+\eta)}{Q_L(u)}\nonumber\\[6pt]
&&\quad\quad +c\times\frac{\s(2u)\s(2u+2\eta)A_L(u)A_L(-u-\eta)}{\s(u-\mu_0)\s(u+\mu_0+\eta)\,Q_L(u)},\label{T-Q-1-B}
\eea
where the functions $a_L(u)$, $d_{L}(u)$, $A_L(u)$ and $Q_L(u)$ are
\bea
\hspace{-1.2truecm}&&\hspace{-1.2truecm}a_L(u)=-\frac{\s(2u+2\eta)}{\s(2u+\eta)}\prod_{\g=\pm}\prod_{l=1}^3\frac{\s(u-\a^{(\g)}_l)}{\s(\a^{(\g)}_{l})}A_L(u),\label{T-Q-2-B}\\[6pt]
\hspace{-1.2truecm}&&\hspace{-1.2truecm}d_L(u)=a_L(-u-\eta)=-\frac{\s(2u)}{\s(2u+\eta)}\prod_{\g=\pm}\prod_{l=1}^3\frac{\s(u+\a^{(\g)}_l+\eta)}{\s(\a^{(\g)}_{l})}A_L(-u-\eta),\label{T-Q-3-B}\\[6pt]
\hspace{-1.2truecm}&&\hspace{-1.2truecm}A_L(u)=\prod_{l=1}^{L}\frac{\s(u+\theta_l+\eta)\s(u-\theta_l+\eta)}{\s(\eta)\,\,\s(\eta)},\quad Q_L(u)=\prod_{j=1}^{L}\frac{\s(u-\lambda_j)\s(u+\lambda_j+\eta)}{\s(\eta)\,\,\s(\eta)}.\label{T-Q-4-B}
\eea
From the above construction of $\bar{\Lambda}_L(u)$, one can verify that it indeed satisfies (\ref{Eigen-Perio})-(\ref{Eigen-8-3}). The quasi-periodicity (\ref{Eigen-Perio}) requires
\bea
2\mu_0=-(L+3)\eta-\sum_{\g=\pm}\sum_{l=1}^3\a^{(\g)}_l.\label{mu-B}
\eea
It is easy to check that if $c$ \textcolor{black}{takes} the value
\bea
c=\lt\{\prod_{\g=\pm}\prod_{l=1}^3\frac{\s(\mu_0+\a_{\textcolor{black}{l}}^{(\g)}+\eta)}{\s(\a_{\textcolor{black}{l}}^{(\g)})}\rt\}\,\frac{Q_{\textcolor{black}{L}}(\mu_0+\eta)}{A_{\textcolor{black}{L}}(\mu_0)},\label{c-B}
\eea
the residues of the expression (\ref{T-Q-1-B}) both at $\mu_0$ and $-\mu_0-\eta$ are vanishing. The regularity of the T-Q relation (\ref{T-Q-1-B}) at the points $\{\lambda_j,\,-\lambda_j-\eta|j=1,\cdots,L\}$ gives rise to the associated BAEs
\bea
\hspace{-1.2truecm}&&\hspace{-1.2truecm}\frac{\s(\lambda_j-\mu_0)\s(\lambda_j-\mu_0-\eta)}{\s(\lambda_j+\mu_0+\eta)\s(\lambda_j+\mu_0+2\eta)}\frac{a_L(\lambda_j)}{d_L(\lambda_j)}
\frac{Q_L(\lambda_j-\eta)}{Q_L(\lambda_j+\eta)}+1
\nonumber\\[6pt]
\hspace{-0.42truecm}&&\hspace{-0.42truecm}\quad=-c\times \frac{\s(2\lambda_j)\,\s(2\lambda_j+2\eta)}{\s(\lambda_j+\mu_0+\eta)\s(\lambda_j+\mu_0+2\eta)}
\frac{A_L(\lambda_j)A_L(-\lambda_j-\eta)}{d_{\textcolor{black}{L}}(\lambda_j)Q_L(\lambda_j+\eta)},\,\,j=1,\cdots,L.\label{BAE-1-B}
\eea

With the special choices of the length of the sites $L=2N$, and the inhomogeneous parameters $\theta_{2l-1}=\frac{1}{4},\,\theta_{2l}=-\frac{1}{4},\,l=1,\cdots N$, the resulting T-Q relation (\ref{T-Q-1-B})-(\ref{c-B}) and the associated BAEs  (\ref{BAE-1-B}) lead to (\ref{T-Q-1})-(\ref{BAE-1}).

\end{document}